\documentclass[universe,article,submit,pdftex]{mdpi} 
\firstpage{1} 
\pubvolume{1}
\issuenum{1}
\articlenumber{0}
\pubyear{2026}
\copyrightyear{2026}
\datereceived{ } 
\daterevised{ } % Comment out if no revised date
\dateaccepted{ } 
\datepublished{ } 
\hreflink{https://doi.org/}

\Title{The skewness of the weak-lensing convergence: a halo-model comparison with simulations}
\TitleCitation{The skewness of the weak-lensing convergence: a halo-model comparison with simulations}
\Author{Pablo Fosalba $^{1,2,}$*}
\AuthorNames{Pablo Fosalba}
\AuthorCitation{Fosalba, P.}
\address{%
$^{1}$ \quad Institute of Space Sciences (ICE, CSIC), Campus UAB, Carrer de Can Magrans s/n, 08193 Barcelona, Spain\\
$^{2}$ \quad Institut d'Estudis Espacials de Catalunya (IEEC), 08034 Barcelona, Spain}
\corres{Correspondence: fosalba@ice.csic.es}
\abstract{We model the skewness of the weak-lensing convergence, $\Sthree$, with the halo model and compare it with the all-sky light-cone MICE Grand Challenge (MICE-GC) simulation for source redshifts between $z_s=0.5$ and $1.4$, from arcminute to degree scales. The halo model is built from the linear power spectrum, a mass function and a concentration--mass relation measured on the simulated haloes, mass-conserving truncated NFW profiles, halo bias, a halo exclusion prescription, and tree-level two- and three-halo terms. A key ingredient is the smoothing of the transition between the one- and multi-halo regimes. Without this the model underpredicts the variance by about $30\%$ and overpredicts the skewness by about $35\%$ on arcminute scales. Calibrated at the lowest source redshift alone, the model reproduces $\Sthree$ to $\simeq2\%$ at $z_s=0.5$ and predicts it to better than $3\%$ at $z_s=1.0$ and $1.4$. We show that the calibrated halo model outperforms existing fitting formulae for the non-linear matter bispectrum across the full redshift range considered, in particular for low source redshifts and on arcminute scales. This accuracy is sufficient for the use of higher-order convergence moments in precision cosmology.}

\newcommand{\Msun}{M_\odot}
\newcommand{\hMpc}{h^{-1}\mathrm{Mpc}}
\newcommand{\kbar}{\bar\kappa}
\newcommand{\Sthree}{S_3^{\kappa}}
\newcommand{\dd}{\mathrm{d}}
\newcommand{\ex}[1]{\left\langle #1 \right\rangle}
\renewcommand{\vec}[1]{\boldsymbol{#1}}

\begin{document}
\nolinenumbers

\section{Introduction}
\label{sec:intro}

Weak gravitational lensing probes the total matter distribution of the universe directly, and the
low-order connected moments of the smoothed convergence $\kappa$ are the simplest measures of
its non-Gaussianity. The leading one is the reduced skewness, $\Sthree=\ex{\kappa^3}_c/\ex{\kappa^2}_c^2$,
which sets the first correction to a Gaussian in the Edgeworth and Gamma expansions of weakly
non-Gaussian PDFs \citep{GaztanagaFosalbaElizalde2000}. 
Gravitational instability from Gaussian initial conditions generates the hierarchy 
$\ex{\kappa^n}_c\propto\ex{\kappa^2}_c^{\,n-1}$, so that hierarchical ratios such as $\Sthree$ are
predicted to be nearly insensitive to the amplitude
of fluctuations and only weakly scale-dependent on large scales, where their values follow from mode coupling of perturbation theory \citep{BernardeauVWM1997,FosalbaGaztanaga1998,GaztanagaBernardeau1998,Bernardeau2002}.
On arcminute scales, which carry most of the signal in weak-lensing surveys, $\Sthree$ is instead
set by the abundance and internal structure of collapsed haloes \citep{CooraySheth2002}.

The skewness of the projected density and convergence fields has been computed in perturbation
theory and with the spherical collapse model
\citep{BernardeauVWM1997,FosalbaGaztanaga1998,GaztanagaBernardeau1998,Hui1999,MunshiJain2000},
with fitting formulae for the non-linear matter bispectrum
\citep{ScoccimarroCouchman2001,GilMarin2012,Takahashi2020}, and in the halo model
\citep{CoorayHu2001,TakadaJain2003,FosalbaPanSzapudi2005}. Second- and third-order convergence
moments have been proposed as cosmological probes on the basis of simulated maps
\citep{VanWaerbeke2001,Higuchi2016,Vicinanza2016,Vicinanza2018}, and third-order lensing statistics have
now been measured in survey data, from the first detections of the aperture-mass and convergence skewness
\citep{Jarvis2004,VanWaerbeke2013,Fu2014} to cosmological analyses of the Dark Energy Survey (DES)
and the Kilo-Degree Survey (KiDS) based on moments of convergence maps \citep{Gatti2022,Gatti2024}
and on the third-order aperture mass \citep{Burger2024,Gomes2025}.

The halo model describes any clustering statistic in terms of the abundance, density profiles and
spatial distribution of dark-matter haloes
\citep{Seljak2000,PeacockSmith2000,MaFry2000,ScoccimarroShethHuiJain2001,CooraySheth2002}.
\citet{CoorayHu2001} first applied it to the weak-lensing bispectrum which they decomposed 
into one-, two- and three-halo contributions. The model is accurate wherever a single term dominates, but the
plain sum of terms is known to fail in the transition between the one- and two-halo
regimes, on separations comparable to the size of haloes. For the power spectrum this transition is usually
treated by smoothing the two regimes with a calibrated exponent \citep{Mead2015,Mead2021}. For the
skewness the transition extends over most of the arcminute range accessible to lensing surveys.

In this paper we construct a halo model for $\Sthree$ whose ingredients are stated explicitly and, as far as possible, fixed by the simulation against which it is tested: the MICE Grand Challenge (MICE-GC) light cone \citep{Fosalba2015a,Crocce2015,Fosalba2015}.
Model and simulation share the same top-hat filter. We compare the halo model with two fitting formulae 
for the non-linear matter bispectrum which have no ingredient in common with it beyond the projection, and rank the three
predictions with a $\chi^2$ statistic built from the full covariance of the measurements across scales and
source redshifts.
Section~\ref{sec:sims} describes the simulation and the measurements, Section~\ref{sec:halomodel}
the halo model, Section~\ref{sec:nlb} the bispectrum models,
Section~\ref{sec:results} the comparison with the simulation, and Section~\ref{sec:conclusions} our discussion and 
conclusions. Appendix~\ref{app:errors} describes the estimation of errors and covariance, and Appendix~\ref{app:nlb} summarizes the bispectrum fits.

% ===========================================================================
\section{Simulation and measurements}
\label{sec:sims}

\subsection{The MICE-GC simulation and convergence maps}
MICE-GC \citep{Fosalba2015a,Crocce2015,Fosalba2015} is a
collisionless $N$-body simulation of $4096^3\simeq6.9\times10^{10}$ dark-matter particles in a periodic
box of side $L=3072\,\hMpc$, run with \textsc{gadget-2} \citep{Springel2005} with a force
softening of $50\,h^{-1}$kpc and a particle mass $m_p=2.93\times10^{10}\,\Msun h^{-1}$. The
cosmology is flat $\Lambda$CDM with $\Omega_m=0.25$, $\Omega_\Lambda=0.75$, $\Omega_b=0.044$,
$h=0.70$, $n_s=0.95$ and $\sigma_8=0.80$. All-sky convergence maps are constructed from the
light-cone outputs in the Born approximation following the onion-shell decomposition of
\citet{Fosalba2008,Fosalba2015}, and stored as \textsc{healpix} \citep{Gorski2005} maps with
$N_{\rm side}=4096$ (pixel side $0.86'$). We use three source planes, $z_s=0.5$, $1.0$ and $1.4$; the
first serves to calibrate the halo model and the other two to test its predictions
(Section~\ref{sec:smoothing}).

\subsection{Top-hat smoothing and moments}
\label{sec:tophat}
We smooth the convergence maps with a circular top hat of angular radius $\theta$, the same filter
used in the model predictions of Sections~\ref{sec:halomodel} and \ref{sec:nlb}, so that measurements
and predictions refer to exactly the same smoothing. Each map is expanded in spherical harmonics and
multiplied by the window of a spherical cap of radius $\theta$,
\begin{equation}
W_\ell(\theta)=\frac{P_{\ell-1}(\cos\theta)-P_{\ell+1}(\cos\theta)}{(2\ell+1)(1-\cos\theta)},
\qquad W_0=1,
\label{eq:Wl}
\end{equation}
which reduces to $2J_1(\ell\theta)/(\ell\theta)$ in the flat-sky limit, before transforming back to
real space. For radii larger than about four native pixels the filtered maps agree to better than
$1\%$ with direct averages of the native map over discs of the same radius. From the smoothed field
$\kbar(\theta)$ we form
\begin{equation}
\Sthree(\theta)=\frac{\ex{\kbar^3}_c}{\ex{\kbar^2}_c^{2}}
\label{eq:S3def}
\end{equation}
at the seven radii $\theta=\sqrt{3/\pi}\,(3600'/N_{\rm side})$, $N_{\rm side}=2048,\dots,32$, that is
$\theta=1.72'$, $3.44'$, $6.87'$, $13.7'$, $27.5'$, $55.0'$ and $110'$. Measurements on maps degraded to
coarser \textsc{healpix} pixels are equivalent to circular cells of the same area, of radius
$\theta_R=\sqrt{\Omega_{\rm pix}/\pi}$, provided the pixels are close to regular polygons
\citep{Gaztanaga1994,Salvador2019}.

\subsection{Errors and covariance}
\label{sec:errors}
Errors are estimated with a delete-one jackknife over $192$ equal-area \textsc{healpix} regions. The
same region is removed at every radius and source redshift, so that the jackknife also yields the
covariance between radii and between source planes. The full-sky light cone repeats the simulation
box beyond a comoving distance $L/2$, and the jackknife errors at $z_s\ge1$ are therefore inflated by a
factor $\sqrt R$, computed from the lensing-weighted fraction of repeated volume; for $\Sthree$ it is
$1$ at $z_s=0.5$, $1.03$--$1.05$ at $z_s=1.0$ and $1.22$--$1.32$ at $z_s=1.4$. The fractional error on
$\Sthree$ then grows from $0.4$--$0.7\%$ at $1.7'$ to $5$--$11\%$ at $55'$ and $12$--$32\%$ at $110'$
(Table~\ref{tab:res}). In the model comparison we add a $1.5\%$ systematic floor in quadrature, which
also regularises the inverse covariance; details are given in Appendix~\ref{app:errors}. Since the
moments are measured on the full sky, no integral-constraint correction is required; estimators
built from sub-patches, with moments taken about each patch mean, would be biased low by about $2\%$
at $30'$ and $8\%$ at $2^\circ$ unless corrected as in \citet{HuiGaztanaga1998}.

% ===========================================================================
\section{The halo model}
\label{sec:halomodel}

For sources at comoving distance $\chi_s$ the convergence is the weighted projection of the matter density contrast,
\begin{equation}
\kappa(\vec\theta)=\int_0^{\chi_s}\!\dd\chi\;q(\chi)\,\delta(\chi\vec\theta,\chi),
\label{eq:kappa}
\end{equation}
with lensing efficiency $q(\chi)=(3\Omega_m H_0^2/2c^2)\,\chi(\chi_s-\chi)/[\chi_s\,a(\chi)]$.
We denote the connected moments of the top-hat-smoothed field by $k_n(\theta)\equiv\ex{\kbar^n}_c$,
so that $\Sthree=k_3/k_2^2$. In the halo model each moment is the sum of a one-halo term, from pairs
or triplets of points in the same halo, and multi-halo terms, from points in distinct haloes. The
model is specified by eight ingredients:
\begin{enumerate}\setlength{\itemsep}{2pt}\setlength{\parskip}{0pt}
\item the cosmology and the linear matter power spectrum (Section~\ref{sec:plin});
\item the halo mass function, calibrated on the MICE-GC haloes (Section~\ref{sec:hmf});
\item the halo density profile: a truncated NFW profile that contains the halo mass, with
concentrations measured on the MICE-GC haloes (Section~\ref{sec:profile});
\item the one-halo term (Section~\ref{sec:onehalo});
\item the halo bias, with a large-scale consistency term (Section~\ref{sec:bias});
\item halo exclusion (Section~\ref{sec:exclusion});
\item the two- and three-halo terms at tree level (Section~\ref{sec:multihalo});
\item the smoothing of the transition between the one- and two-halo regimes
(Section~\ref{sec:smoothing}).
\end{enumerate}
Ingredients 1--7 contain no parameter adjusted to the convergence moments. Ingredient 8 has four
parameters, common to all source redshifts and calibrated at $z_s=0.5$ alone, on the HMcode variance
and the MICE-GC skewness; the model at $z_s=1.0$ and $1.4$ is therefore a prediction. We illustrate the
ingredients at $z_s=1$, the intermediate source plane.

\subsection{Cosmology and linear power spectrum}
\label{sec:plin}
We adopt the MICE-GC cosmology. The linear power spectrum $P_{\rm lin}(k,z)$ is computed with
\textsc{camb} \citep{Lewis2000} and normalised to $\sigma_8=0.80$. It determines the peak height
$\nu=\delta_c/\sigma(M,z)$ that enters the mass function and the bias, and the multi-halo terms of
Section~\ref{sec:multihalo}. Halo quantities are evaluated with \textsc{colossus} \citep{Diemer2018}.

\subsection{Halo mass function}
\label{sec:hmf}
\begin{figure}[H]
\centering
\includegraphics[width=0.85\textwidth]{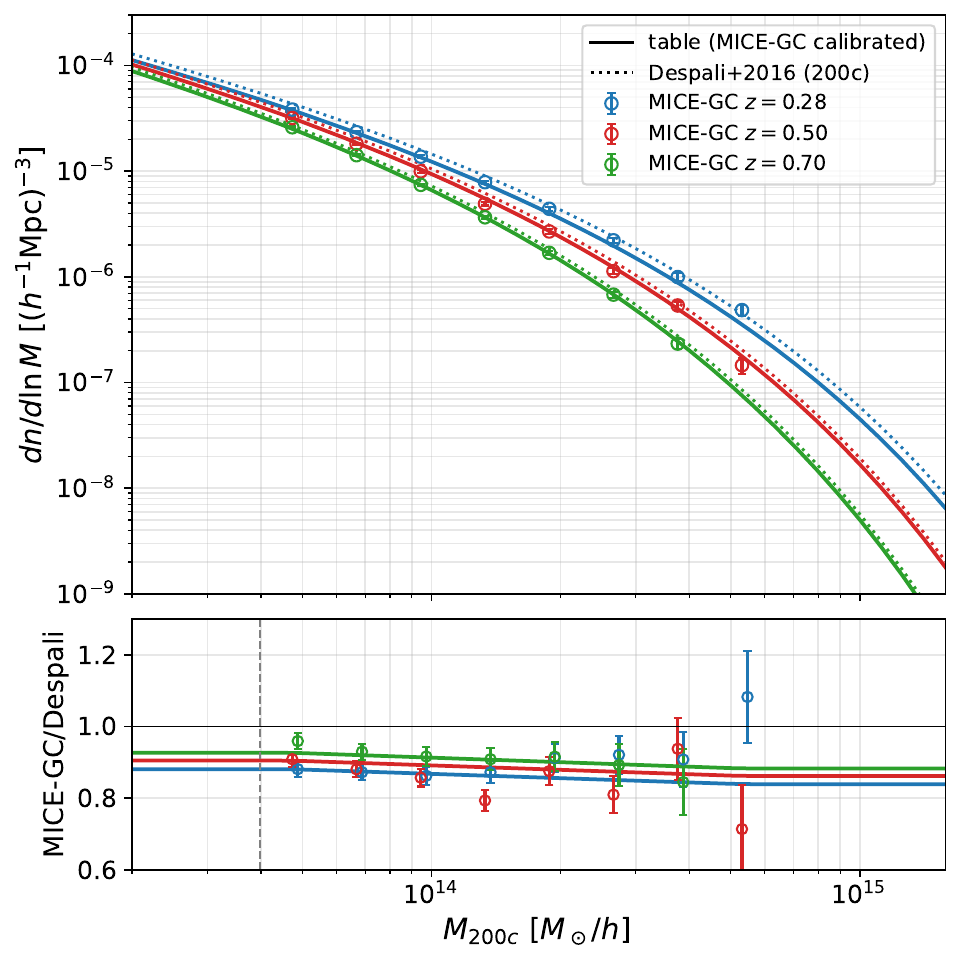}
\caption{Halo mass function measured in MICE-GC (open circles) at $z=0.28$, $0.50$ and $0.70$, compared
with the \citet{Despali2016} fit (dotted) and with the calibrated mass function adopted in the model
(solid). Lower panel: ratio to the Despali fit; the vertical dashed line marks the completeness limit
of the NFW-fitted masses.}
\label{fig:hmf}
\end{figure}

The mass function is calibrated on the MICE-GC friends-of-friends halo catalogue \citep{Crocce2015},
with the masses $M_{200c}$ of the MICE-GC halo-properties catalogue \citep{Gonzalez2022}. These are
obtained by least-squares fits of an NFW profile to the spherically averaged three-dimensional density
profile of each halo with at least $10^3$ particles, measured about a shrinking-sphere centre and fitted
outside $50\,h^{-1}$kpc to avoid the force-softening scale. The sample is complete above
$M_{200c}=10^{13.6}\,\Msun h^{-1}$. We measure $\dd n/\dd\ln M$ in three redshift bins,
$z\in[0.15,0.35]$, $[0.45,0.55]$ and $[0.65,0.75]$ (median redshifts $0.28$, $0.50$ and $0.70$), in
bins of $0.15$ dex above $10^{13.6}\,\Msun h^{-1}$ containing at least 25 haloes, using the exact sky
fraction of the light cone (one octant), and fit its ratio to the
\citet{Despali2016} mass function for $M_{200c}$ as
\begin{equation}
\ln R(M,z)=a+b\,(\log_{10}M-14)+c\,(z-0.5),
\label{eq:hmfratio}
\end{equation}
with $a=-0.116\pm0.008$, $b=-0.046\pm0.030$ and $c=+0.121\pm0.042$ ($\chi^2=28$ for 20 degrees of
freedom, 23 bins): MICE-GC contains about $10\%$ fewer haloes than the Despali fit at
$5\times10^{13}\,\Msun h^{-1}$ and $13\%$ fewer at $3\times10^{14}\,\Msun h^{-1}$ (Fig.~\ref{fig:hmf}).
The model uses $R(M,z)$ times the Despali form, with $R$ frozen at its boundary value outside the fitted
range ($10^{13.7}$--$10^{14.7}\,\Msun h^{-1}$, $z=0.28$--$0.70$). Below $10^{13.7}\,\Msun h^{-1}$ this
is an extrapolation, but such haloes contribute little to the skewness (Section~\ref{sec:onehalo}).
The one-halo integrals extend over $5\times10^{11}$--$3\times10^{15}\,\Msun h^{-1}$ and the multi-halo
integrals over $10^{10}$--$3\times10^{15}\,\Msun h^{-1}$.

\subsection{Halo density profile}
\label{sec:profile}
Haloes are taken to be spherical, with the NFW profile \citep{NFW1997},
\begin{equation}
\rho(r)=\frac{\rho_s}{(r/r_s)(1+r/r_s)^2},\qquad r<r_t=\eta_t\,r_{200c},
\label{eq:nfw}
\end{equation}
and $\rho=0$ beyond the truncation radius $r_t$. The concentration $c=r_{200c}/r_s$ follows a fit to the
concentrations of the MICE-GC haloes, obtained from the same NFW fits to their density profiles as the
masses (Section~\ref{sec:hmf}; \citealt{Gonzalez2022}),
\begin{equation}
c_{200c}(M,z)=4.0\,\Big(\frac{M}{10^{14}\,\Msun h^{-1}}\Big)^{-0.03}(1+z)^{0.03},
\label{eq:cM}
\end{equation}
which is nearly independent of mass and redshift over the range that dominates the moments. We
truncate at $\eta_t=2$, close to the splashback radius \citep{More2015}, and fix the normalisation by
requiring that the truncated profile contain the halo mass,
\begin{equation}
4\pi\rho_s r_s^3\,m(\eta_t c)=M,\qquad m(x)=\ln(1+x)-\frac{x}{1+x} .
\label{eq:rhos}
\end{equation}
The more common choice of normalising to $M$ within $r_{200c}$ and extending the profile to $r_t$
assigns each halo $m(\eta_t c)/m(c)\simeq1.6$ times its mass for $c\simeq4$, so that the mass in haloes
exceeds the mean matter density; at $z_s=1$ it raises the model variance by $30$--$82\%$ between $14'$
and $1.7'$. In the one-halo term we use the exact projection of the truncated profile
\citep{TakadaJain2003}, $\Sigma(R)=2\rho_s r_s\,f(R/r_s;\eta_t c)$, which vanishes at $R=r_t$ and
encloses the three-dimensional mass. Projecting the untruncated profile and cutting it at $R=r_t$
would instead place $15$--$23\%$ more mass inside $r_t$ (for $c=3$--$10$) and raise the one-halo moments
by $10$--$30\%$. The multi-halo terms use the Fourier transform $u(k\,|\,M,z)$ of
Eq.~(\ref{eq:nfw}), normalised to $u(k\!\to\!0)=1$.

The relation is expressed in terms of the friends-of-friends mass; refitting the same concentrations
as a function of the fitted $M_{200c}$ changes $c$ by less than $8\%$ between $10^{14}$ and
$5\times10^{14}\,\Msun h^{-1}$, with a sub-per-cent effect on $\Sthree$. These concentrations exceed those of the \citet{Diemer2019} relation by $10$--$17\%$ at $z\simeq0.7$.
Adopting the latter, with the transition smoothing of Section~\ref{sec:smoothing} recalibrated,
changes $\Sthree$ by at most $1.5\%$, at the smallest radius. An Einasto profile \citep{Gao2008},
denser than NFW at intermediate radii, raises $\Sthree$ by a few per cent at the smallest radii only;
we retain the NFW form.

\subsection{One-halo term}
\label{sec:onehalo}
A halo of mass $M$ at distance $\chi$ produces, at angular separation $\vartheta$ from its centre, a
convergence $\Sigma(\chi\vartheta)/\Sigma_{\rm cr}(\chi)$, where $\Sigma$ is the projected profile of
Section~\ref{sec:profile} and $\Sigma_{\rm cr}$ the critical surface density for lenses at $\chi$. Averaged
over a top hat of radius $\theta$ whose centre lies at $\vec\theta_c$ from the halo centre, this
convergence is
\begin{equation}
\kbar_M(\vec\theta_c\,|\,\theta)=\frac{1}{\pi\theta^2}\int_{|\vec\vartheta-\vec\theta_c|\le\theta}\!\dd^2\vartheta\;
\frac{\Sigma(\chi|\vec\vartheta|)}{\Sigma_{\rm cr}(\chi)} ,
\label{eq:kbarM}
\end{equation}
and the one-halo cumulants are
\begin{equation}
k_n^{1h}(\theta)=\int\!\dd\chi\int\!\dd\ln M\,\frac{\dd n}{\dd\ln M}\;
\chi^2\!\int\!\dd^2\theta_c\,\big[\kbar_M(\vec\theta_c\,|\,\theta)\big]^n ,
\label{eq:k1h}
\end{equation}
The inner integral, over all positions of the aperture relative to the halo, is evaluated exactly in
real space from the overlap of the aperture with circles of constant projected radius; the lensing
weight enters through $\Sigma_{\rm cr}$.

\begin{figure}[H]
\centering
\includegraphics[width=\textwidth]{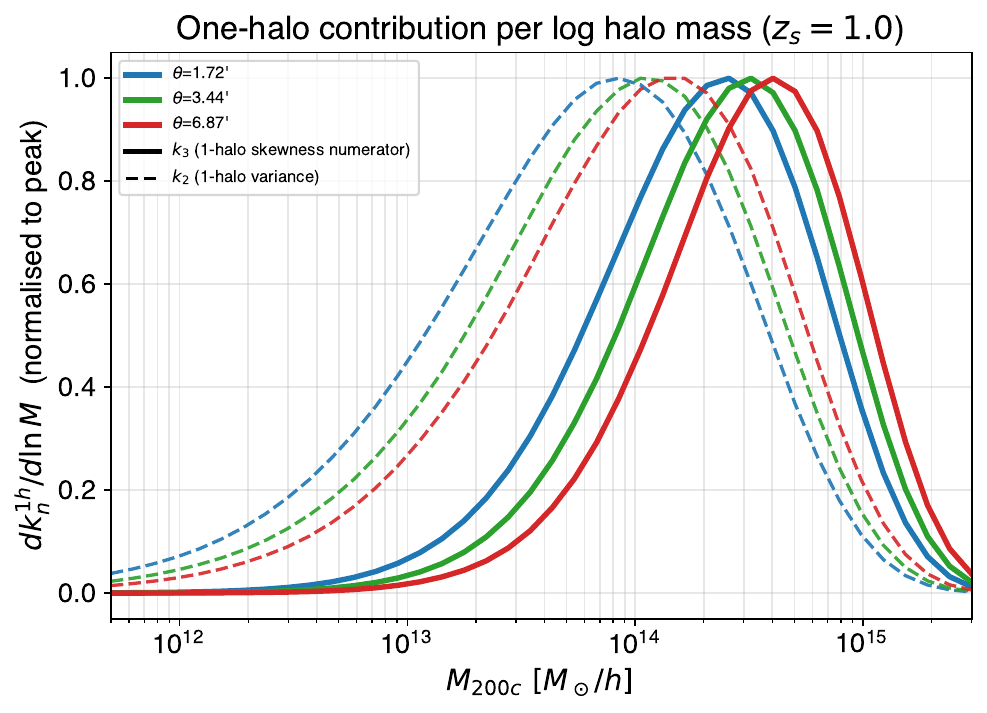}
\caption{One-halo contribution per logarithmic mass interval to the variance (dashed) and to the
third moment (solid) for top-hat radii of $1.72'$, $3.44'$ and $6.87'$ at $z_s=1$, each normalised to
its maximum.}
\label{fig:mass}
\end{figure}

Figure~\ref{fig:mass} shows which haloes build the one-halo moments at $z_s=1$. At $1.7'$ the third
moment is dominated by $M\simeq2.6\times10^{14}\,\Msun h^{-1}$ ($16$--$84\%$ range
$5.2\times10^{13}$--$5.0\times10^{14}$), shifting to $4\times10^{14}\,\Msun h^{-1}$ at $6.9'$, whereas the
variance is built by less massive haloes, peaking at $8.5\times10^{13}$--$1.3\times10^{14}\,\Msun h^{-1}$
with a tail down to $10^{13}$. These ranges barely change with source redshift and lie mostly within
the range where the mass function is measured. Once the transition is smoothed
(Section~\ref{sec:smoothing}), single haloes account for two thirds of $\Sthree$ at $1.7'$, $46\%$ at
$6.9'$ and $18\%$ at $27'$ ($z_s=1$), the remainder coming from the two- and three-halo terms. Haloes
below $10^{13}\,\Msun h^{-1}$ contribute $1.0\%$ of $\Sthree$ at $1.7'$ and less at larger radii, so
the extrapolation of the mass function (Section~\ref{sec:hmf}) has no appreciable effect. On arcminute
scales the skewness is therefore a probe of group- and cluster-mass haloes,
$10^{14}$--$10^{15}\,\Msun h^{-1}$, and, through the transition, of their outer profiles.

\subsection{Halo bias}
\label{sec:bias}
Haloes trace the large-scale matter field with the linear bias $b_1(M,z)$ of \citet{Tinker2010}, the
second-order bias $b_2(b_1)$ of \citet{Lazeyras2016}, and the tidal bias fixed to its co-evolution
value, $b_{s^2}=-\tfrac27(b_1-1)$ \citep{Baldauf2012,Chan2012}. We define the bias-weighted profile
integrals
\begin{equation}
I^{\beta}_{\mu}(k_1,\dots,k_\mu)=\!\int\!\dd\ln M\,\frac{\dd n}{\dd\ln M}\,
\Big(\frac{M}{\bar\rho_m}\Big)^{\!\mu} b_\beta\prod_{i=1}^{\mu}u(k_i|M),
\label{eq:Imu}
\end{equation}
with $b_0\equiv1$. Over a finite mass range $I^1_1(k\!\to\!0)$ falls short of unity, the value
required for matter to be unbiased with respect to itself on large scales. We add the missing
contribution, $1-\int\dd\ln M\,(\dd n/\dd\ln M)(M/\bar\rho_m)b_1$, as a term with $u=1$, and likewise
impose vanishing large-scale limits on the $b_2$ and $b_{s^2}$ integrals. The two-halo power then
reduces to the linear spectrum on large scales.

\subsection{Halo exclusion}
\label{sec:exclusion}
Distinct haloes cannot overlap, which suppresses their correlation on scales below the halo size.
We multiply the halo--halo linking power in the multi-halo terms by the top-hat window
\begin{equation}
W_{\rm exc}(k)=\frac{3\left[\sin x-x\cos x\right]}{x^3},\qquad x=kR_{\rm exc},
\label{eq:wexc}
\end{equation}
with a comoving exclusion radius $R_{\rm exc}=2\,\hMpc$, comparable to the truncation radius of the
haloes that dominate the moments. Without exclusion, at fixed transition smoothing, the variance rises
by up to $8\%$ and $\Sthree$ falls by $10\%$ at $1.7'$, $5\%$ at $7'$ and $3\%$ at $14'$ ($z_s=1$).

\subsection{Two- and three-halo terms}
\label{sec:multihalo}
The multi-halo terms are computed at tree level, with the two-halo power spectrum and the two- and three-halo bispectra
\begin{align}
P^{2h}(k)&=\big[I^1_1(k)\big]^2 P_{\rm lin}(k)\,W_{\rm exc}(k),
\label{eq:P2h}\\
B^{2h}&=I^1_1(k_1)\,I^1_2(k_2,k_3)\,P_{\rm lin}(k_1)W_{\rm exc}(k_1)+\text{2 cyc.},
\label{eq:B2h}\\
B^{3h}&=\Big[2F_2(\vec k_1,\vec k_2)\,I^1_1(k_3)+I^2_1(k_3)
\nonumber\\
&\quad+I^{s^2}_1(k_3)\big(\mu_{12}^2-\tfrac13\big)\Big]
\nonumber\\
&\quad\times I^1_1(k_1)I^1_1(k_2)P_{\rm lin}(k_1)P_{\rm lin}(k_2)+\text{2 cyc.},
\label{eq:B3h}
\end{align}
where $F_2$ is the tree-level perturbation-theory kernel, $\mu_{12}=\hat{\vec k}_1\!\cdot\!\hat{\vec
k}_2$, and $I^{s^2}_1$ is Eq.~(\ref{eq:Imu}) with $b_{s^2}$ in place of $b_\beta$. The use of the linear
spectrum and of the tree-level kernel is deliberate: the non-linear spectrum and effective
non-linear kernels \citep{GilMarin2012} already contain the clustering of matter within haloes,
which is described by the one-halo term, and including them here would count it twice. On large
scales $B^{3h}$ reduces to the tree-level matter bispectrum.

In the Limber approximation, with the top-hat window $W(x)=2J_1(x)/x$, the multi-halo contributions to the moments read
\begin{equation}
k_2^{2h}(\theta)=\!\int\!\dd\chi\,q^2\!\int\!\frac{k\,\dd k}{2\pi}\,
   P^{2h}(k,z)\,W^2(k\chi\theta),
\label{eq:k2_2h}
\end{equation}
\begin{equation}
\begin{aligned}
k_3^{2h+3h}(\theta)={}&\int\!\dd\chi\,q^3\!\int\!
   \frac{\dd^2\vec k_1\,\dd^2\vec k_2}{(2\pi)^4}\\
   &\times\,W_1W_2W_3\,\big[B^{2h}+B^{3h}\big](\vec k_1,\vec k_2,\vec k_3;z),
\end{aligned}
\label{eq:k3_2h3h}
\end{equation}
with $\vec k_3=-\vec k_1-\vec k_2$ and $W_i=W(k_i\chi\theta)$. We denote by $k_n^{\rm mh}$ the sum of
the multi-halo contributions to $k_n$.

\subsection{Smoothing of the one- to two-halo transition}
\label{sec:smoothing}
\begin{figure}[H]
\centering
\includegraphics[width=0.8\textwidth]{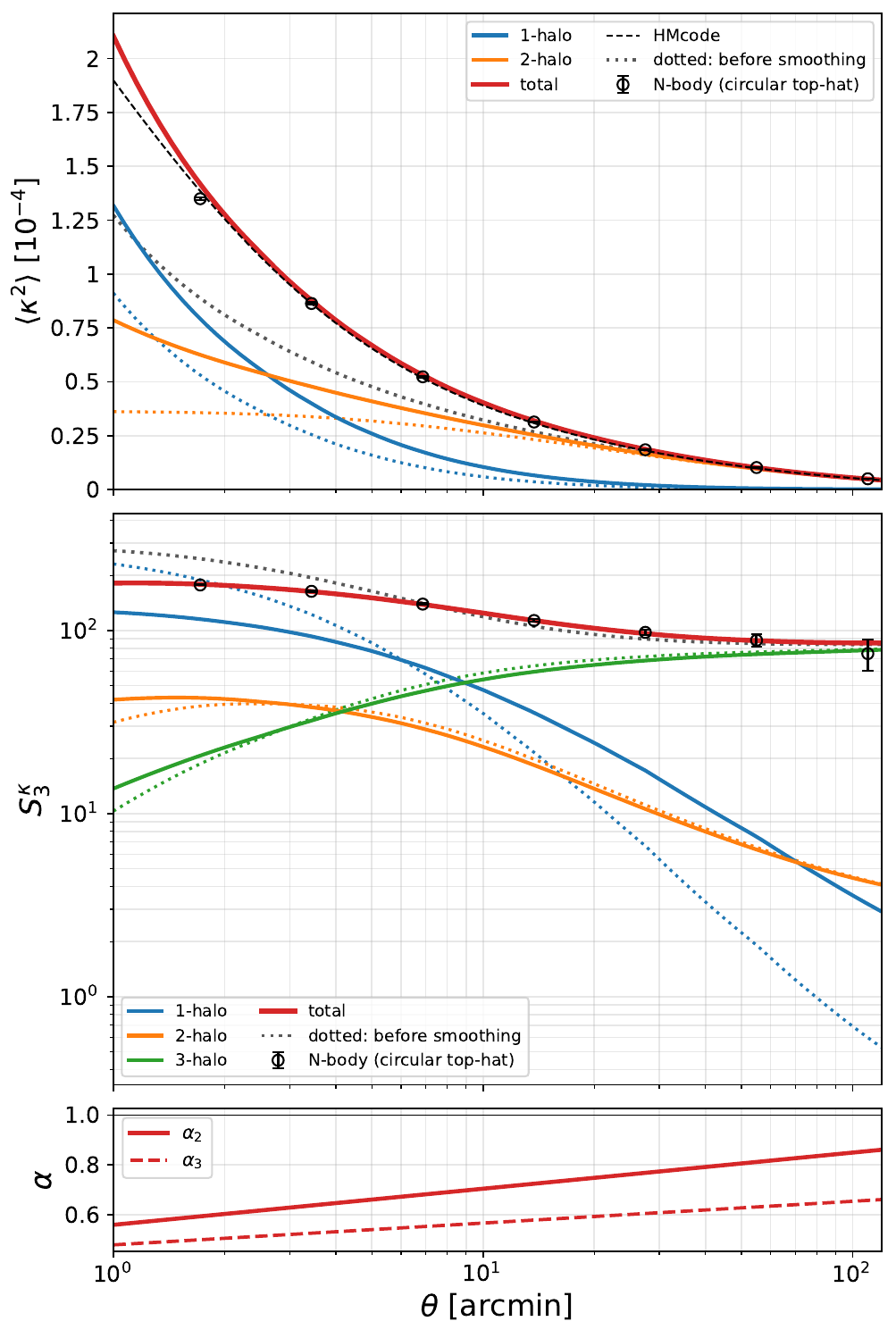}
\caption{The one- to two-halo transition at $z_s=1$, where the model is a prediction. {\it Top:}
variance from the one-halo (blue) and two-halo (orange) terms and their total (red), before (dotted)
and after (solid) the smoothing, together with HMcode (black dashed) and the MICE-GC measurement
(circles). After smoothing, the total is apportioned between the one-halo and multi-halo terms in
proportion to $(k_n^{1h})^{\alpha_n}$ and $(k_n^{\rm mh})^{\alpha_n}$. {\it Middle:} $\Sthree$ (red) and
its one-halo (blue), two-halo (orange) and three-halo (green) contributions, each part of the third
moment being divided by the square of the total variance, before (dotted) and after (solid) the
smoothing. {\it Bottom:} transition exponents $\alpha_2$ and $\alpha_3$ of Eqs.~(\ref{eq:alpha}) and
(\ref{eq:alphafit}).}
\label{fig:diag}
\end{figure}

With ingredients 1--7 the halo model is self-consistent, but the plain sum
$k_n=k_n^{1h}+k_n^{\rm mh}$ fails in the transition regime. At $z_s=1$ the variance falls $34\%$, $31\%$,
$24\%$ and $15\%$ below the simulation at $1.7'$, $3.4'$, $6.9'$ and $14'$, while $\Sthree$ is $39\%$
too high at $1.7'$ and $7$--$8\%$ too low at $14$--$28'$ (Fig.~\ref{fig:diag}). The same pattern
holds for the other source planes, with variance deficits of up to $32\%$ ($z_s=0.5$) and $34\%$
($z_s=1.4$).

This deficit is a well-known shortcoming of the halo model. On separations comparable to halo sizes
several approximations break down simultaneously: haloes are neither spherical nor sharply bounded,
part of the mass resides outside haloes or in infalling material, and exclusion and the scale
dependence of the bias are treated only approximately. None of these effects is included in either
term. Following HMcode \citep{Mead2015,Mead2021}, we replace the sum by
\begin{equation}
k_n=\Big[\big(k_n^{1h}\big)^{\alpha_n}+\big(k_n^{\rm mh}\big)^{\alpha_n}\Big]^{1/\alpha_n} .
\label{eq:smooth}
\end{equation}
Where one term dominates, Eq.~(\ref{eq:smooth}) returns that term for any $\alpha_n$; where the two are
comparable, $\alpha_n<1$ enhances the total. The smoothing thus acts only in the transition and
leaves the deep one-halo and multi-halo regimes unaffected. Unlike HMcode, which smooths the
three-dimensional power spectrum at each redshift, we apply Eq.~(\ref{eq:smooth}) to the projected
moments.

We let both exponents vary logarithmically with the top-hat radius,
\begin{equation}
\alpha_n(\theta)=A_n+B_n\ln\!\Big(\frac{\theta}{10'}\Big),\qquad n=2,3 .
\label{eq:alpha}
\end{equation}
The four parameters are calibrated at the lowest source redshift, $z_s=0.5$, and used without change
at $z_s=1.0$ and $1.4$, where the model is thus a prediction. The calibration uses the variance and the
skewness at the six radii $1.7'\le\theta\le55'$. For the variance we take as target the projected
HMcode variance, i.e. that of the HMcode-2020 non-linear power spectrum \citep{Mead2021} as
implemented in \textsc{camb}, as do the bispectrum models of Section~\ref{sec:nlb}; it
reproduces the MICE-GC variance to $1$--$4\%$. For the skewness we use the MICE-GC measurements. The
residuals in $[\ln k_2,\ln\Sthree]$ are weighted with the jackknife covariance of the simulated
variance and skewness across radii (Appendix~\ref{app:errors}), which yields
\begin{equation}
\begin{aligned}
A_2&=0.704\pm0.012, & B_2&=0.063\pm0.007,\\
A_3&=0.566\pm0.018, & B_3&=0.038\pm0.010,
\end{aligned}
\label{eq:alphafit}
\end{equation}
with $\chi^2=2.4$ for 8 degrees of freedom and correlation coefficients of $0.6$--$0.9$ between the
parameters. The exponents rise from $\alpha_2=0.59$ and $\alpha_3=0.50$ at $1.7'$ to $0.81$ and $0.63$ at
$55'$. Changing the systematic floor from $1$ to $2\%$ moves them by less than $0.005$. The $110'$
point is excluded, since the model there is dominated by the multi-halo terms and is insensitive to
$\alpha_n$, and the measurement carries errors of $12$--$32\%$.

Both scale dependences are required. A single constant exponent for the two moments reproduces
$\Sthree$ at best to $16\%$ ($\alpha=0.83$, with the variance then off by up to $25\%$), and separate
constants for $k_2$ and $k_3$ at best to $13\%$ ($\alpha_2=0.68$, $\alpha_3=0.58$). Tying the exponents,
$\alpha_3=C\alpha_2$, forces the slope of $\alpha_3$ to be $C$ times that of $\alpha_2$; fitted to the
MICE-GC variance and $\Sthree$ of the three source planes, this three-parameter form ($C=0.85$) leaves
$\Sthree$ up to $6$--$7\%$ below the simulation between $7'$ and $30'$ at every redshift. The
four-parameter fits instead prefer $B_3\simeq(0.4$--$0.6)\,B_2$, a third-moment exponent that grows more
slowly with scale than that of the variance. In all cases the third moment requires a stronger
enhancement in the transition than the variance, $\alpha_3<\alpha_2$. The result does not hinge on the
choice of variance target: calibrating on the MICE-GC variance at $z_s=0.5$ instead gives
$(A_2,B_2,A_3,B_3)=(0.696,0.048,0.556,0.018)$ and reproduces $\Sthree$ to $3.7\%$, $1.4\%$ and $2.0\%$ at
the three source planes.

% ===========================================================================
\section{Non-linear-bispectrum models}
\label{sec:nlb}

As an independent benchmark we project two fitting formulae for the non-linear matter bispectrum.
They involve no haloes, profiles or bias, and share with the halo model only the projection. In the
Limber approximation the third moment of the top-hat-smoothed convergence is
\begin{equation}
\begin{aligned}
\ex{\kbar^3}(\theta)={}&\int_0^{\chi_s}\!\dd\chi\,q^3\!\int\!
   \frac{\dd^2\vec k_1\,\dd^2\vec k_2}{(2\pi)^4}\\
   &\times\,W_1W_2W_3\,B(k_1,k_2,k_3;z),
\end{aligned}
\label{eq:kappa3}
\end{equation}
and the skewness is $\Sthree=\ex{\kbar^3}/\sigma^4$, where $\sigma^2$ is the variance computed from the
HMcode non-linear power spectrum $P_{\rm NL}$ \citep{Mead2021}.

\subsection{Effective-kernel bispectrum}
The first model has the effective-kernel form
\begin{equation}
B=2\,F_2^{\rm eff}(\vec k_1,\vec k_2)\,P_{\rm NL}(k_1)P_{\rm NL}(k_2)+\text{2 perm.},
\label{eq:bnl}
\end{equation}
with the kernel of \citet{GilMarin2012},
\begin{equation}
F_2^{\rm eff}=\tfrac57\,a_1a_2 + \tfrac12\,\mu_{12}\Big(\frac{k_1}{k_2}+\frac{k_2}{k_1}\Big)b_1b_2
+ \tfrac27\,\mu_{12}^2\,c_1c_2 ,
\label{eq:f2eff}
\end{equation}
where $a_i,b_i,c_i$ depend on $k_i/k_{\rm NL}(z)$, with $k_{\rm NL}^3P_{\rm lin}(k_{\rm NL},z)/2\pi^2=1$, on
the local slope of $P_{\rm lin}$ and on $\sigma_8(z)$, and were calibrated on $N$-body simulations. The
form generalises that of \citet{ScoccimarroCouchman2001}; the coefficient functions are listed in
Appendix~\ref{app:nlb}.

\subsection{BiHalofit}
The second model is \textsc{BiHalofit} \citep{Takahashi2020}, which writes the non-linear matter
bispectrum as the sum of a one-halo-like and a three-halo-like term, with coefficients depending on the
effective spectral slope and on $\sigma_8(z)$. It reproduces the bispectrum of its calibration
simulations to $\sim10\%$ ($15\%$) for $k\lesssim3\,(10)\,h\,{\rm Mpc}^{-1}$. We use a port of the
reference code, validated against it to $0.01\%$, projected with Eq.~(\ref{eq:kappa3}); its form is
summarised in Appendix~\ref{app:nlb}.

% ===========================================================================
\section{Results}
\label{sec:results}

\subsection{Variance and the transition smoothing}
Figure~\ref{fig:diag} illustrates the transition smoothing at $z_s=1$. The one-halo term dominates the
variance on the smallest scales and the multi-halo terms on large scales; the two are comparable over
the arcminute range, and it is there that their plain sum falls short. The smoothing restores the
missing power there while leaving the two asymptotic regimes untouched, so that the model variance
follows the projected HMcode variance, to which it was calibrated, at all three source redshifts,
inheriting its small offsets with respect to MICE-GC (a few per cent at most).

The effect on the skewness depends on scale, because the variance and the third moment are smoothed
with different exponents. Below about $7'$, where the third moment is dominated by single haloes, the
smoothing enhances $k_2$ proportionally more than $k_3$ and lowers $\Sthree$, by about $25\%$ at $1.7'$.
Between $14'$ and $55'$, where the three-halo term takes over, the stronger smoothing of the third
moment ($\alpha_3<\alpha_2$) enhances $k_3$ more and raises $\Sthree$ by several per cent. On degree
scales, where the multi-halo terms dominate both moments, the smoothing has little effect.

\subsection{The skewness}
\begin{figure}[H]
\centering
\includegraphics[width=0.65\textwidth]{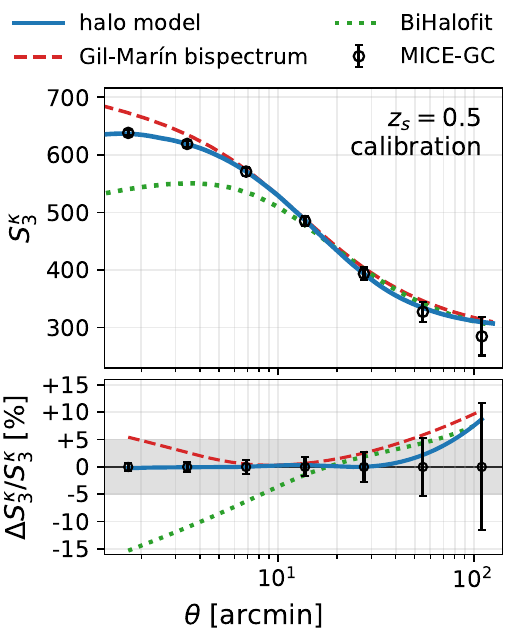}
\caption{Convergence skewness at $z_s=0.5$, the source redshift at which the halo-model transition is
calibrated: halo model (solid), Gil-Mar\'in effective-kernel bispectrum (dashed) and
\textsc{BiHalofit} (dotted), compared with the MICE-GC top-hat measurements (circles). Lower panel:
(model $-$ simulation)/simulation in per cent, with the simulation points and their jackknife errors
(including the box-repetition factor $\sqrt R$) on the zero line; the shaded band marks $\pm5\%$.}
\label{fig:calib}
\end{figure}

\begin{figure}[H]
\begin{adjustwidth}{-\extralength}{0cm}
\centering
\includegraphics[width=\linewidth]{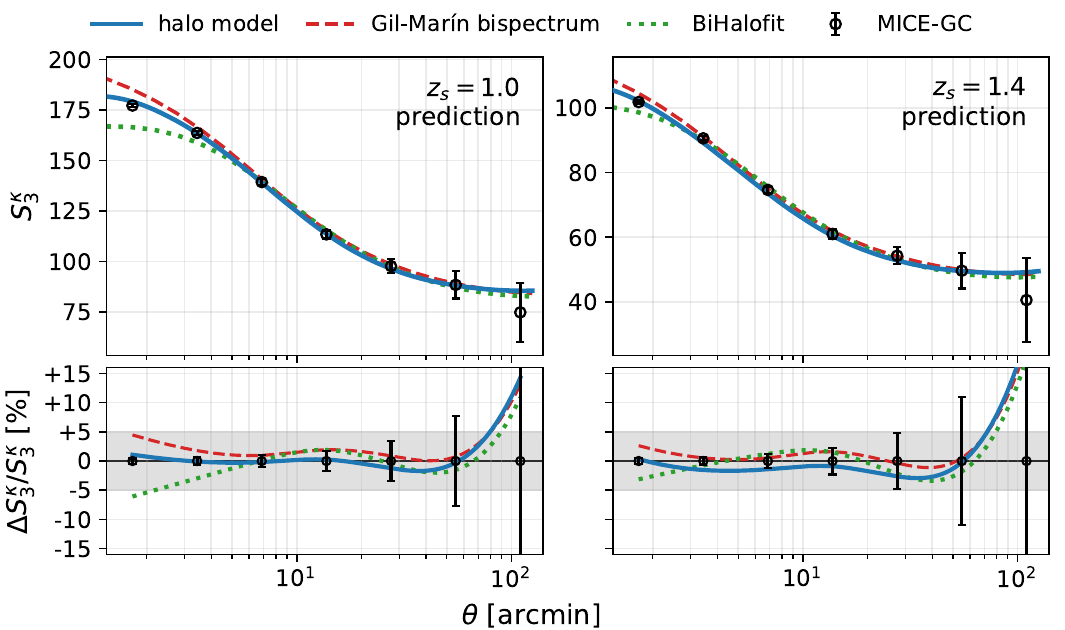}
\end{adjustwidth}
\caption{As Fig.~\ref{fig:calib}, for $z_s=1.0$ (left) and $1.4$ (right). The halo model uses the
transition calibrated at $z_s=0.5$ without modification; these curves are therefore predictions.}
\label{fig:pred}
\end{figure}

Figures~\ref{fig:calib} and \ref{fig:pred} compare the three predictions with the MICE-GC skewness at
the calibration redshift and at the two higher source redshifts, and Table~\ref{tab:res} lists the
residuals. The halo model reproduces the simulation at $z_s=0.5$, where it is calibrated, to about $2\%$,
and predicts it at $z_s=1.0$ and $1.4$ to better than $3\%$ on all sub-degree scales, with residuals
that scatter about zero and remain within the statistical errors. The two bispectrum fits behave
differently. The Gil-Mar\'in kernel is coherently high, by up to about $5\%$ at the smallest radii,
but within a few per cent elsewhere. \textsc{BiHalofit} is accurate at $z_s\ge1$ but strongly
underpredicts the one-halo regime at low source redshift, by up to $15\%$ at $1.7'$ for $z_s=0.5$. At
$110'$ all three models lie above the simulation, but within its large error.

The relative performance thus depends on redshift and scale. For low-redshift sources, where a given
angle corresponds to smaller physical scales, the fits deviate most, in opposite directions, on
arcminute scales. For $z_s\ge1$ all three models are within about $6\%$, but the halo-model residuals
are smaller and alternate in sign rather than being coherently offset. Section~\ref{sec:best}
quantifies these differences with the full covariance.

\begin{table}[H]
\centering
\caption{Residuals (model $-$ simulation)/simulation, in per cent, at the seven top-hat radii, for
the halo model (HM), the Gil-Mar\'in bispectrum (GM) and \textsc{BiHalofit} (BHF). The rows labelled
$\sigma$ give the fractional statistical error of the simulation (192-region jackknife times
$\sqrt R$). The last column is the $\chi^2$ of the six points with $\theta\le55'$, using the
covariance across radii of each source plane and the $1.5\%$ systematic floor
(Appendix~\ref{app:errors}). The halo model is calibrated at $z_s=0.5$.}
\label{tab:res}
\footnotesize
\setlength{\tabcolsep}{3.5pt}
\begin{tabular}{llrrrrrrrr}
\toprule
$z_s$ & & $1.72'$ & $3.44'$ & $6.87'$ & $13.7'$ & $27.5'$ & $55.0'$ & $110'$ & $\chi^2_6$\\
\midrule
0.5 & HM  & $-0.2$ & $-0.1$ & $0.0$ & $+0.3$ & $0.0$ & $+2.2$ & $+8.7$ & 0.4\\
    & GM  & $+5.4$ & $+2.6$ & $+0.5$ & $+0.7$ & $+2.5$ & $+5.8$ & $+10.3$ & 12.7\\
    & BHF & $-15.3$ & $-11.1$ & $-6.3$ & $-1.5$ & $+1.9$ & $+4.4$ & $+8.2$ & 111.6\\
    & $\sigma$ & 0.7 & 0.9 & 1.2 & 1.7 & 2.7 & 5.3 & 11.6 & \\
\midrule
1.0 & HM  & $+1.1$ & $-0.1$ & $-0.2$ & $+0.2$ & $-1.3$ & $-0.3$ & $+14.3$ & 0.9\\
    & GM  & $+4.5$ & $+1.8$ & $+1.0$ & $+1.9$ & $+0.9$ & $+0.7$ & $+13.1$ & 8.8\\
    & BHF & $-6.1$ & $-2.9$ & $+0.1$ & $+1.9$ & $-0.5$ & $-1.5$ & $+10.9$ & 19.7\\
    & $\sigma$ & 0.4 & 0.7 & 1.0 & 1.7 & 3.5 & 7.6 & 19.6 & \\
\midrule
1.4 & HM  & $+0.3$ & $-1.5$ & $-1.4$ & $-0.9$ & $-2.6$ & $-0.2$ & $+21.2$ & 1.8\\
    & GM  & $+2.6$ & $+0.5$ & $+0.5$ & $+1.6$ & $-0.4$ & $+0.5$ & $+19.6$ & 3.4\\
    & BHF & $-3.1$ & $-0.7$ & $+1.2$ & $+1.5$ & $-2.2$ & $-1.8$ & $+17.5$ & 7.0\\
    & $\sigma$ & 0.5 & 0.7 & 1.2 & 2.3 & 4.8 & 11.0 & 31.8 & \\
\bottomrule
\end{tabular}
\end{table}

% ===========================================================================
\section{Discussion and conclusions}
\label{sec:conclusions}

\subsection{Model comparison}
\label{sec:best}
The residuals in Table~\ref{tab:res} are correlated: neighbouring radii share most of their
large-scale modes, and the three source planes are measured on the same sky and share the lenses below
$z_s=0.5$. We therefore compare the models through a single $\chi^2$ over the $18$ values of $\Sthree$
with $1.7'\le\theta\le55'$ and $z_s=0.5$, $1.0$ and $1.4$,
\begin{equation}
\chi^2=\big(\vec S^{\rm mod}-\vec S^{\rm sim}\big)^{T}\,\mathsf{C}^{-1}\big(\vec S^{\rm mod}-\vec S^{\rm sim}\big),
\label{eq:chi2}
\end{equation}
where $\mathsf C$ is the jackknife covariance across radii and source planes, rescaled by the
box-repetition factors and with the $1.5\%$ systematic floor added to its diagonal, and $\mathsf C^{-1}$
includes the Hartlap correction (Appendix~\ref{app:errors}). The halo model has four parameters
adjusted to the simulation, all at $z_s=0.5$, leaving $14$ degrees of freedom; the bispectrum fits have
none adjusted to MICE-GC, and hence $18$.

\begin{table}[H]
\centering
\caption{$\chi^2$ of the three models against the MICE-GC $\Sthree$ at $z_s=0.5$, $1.0$ and $1.4$ and
$1.7'\le\theta\le55'$ (18 points), with the full covariance across radii and source planes from 192
jackknife regions. First block: statistical covariance plus the $1.5\%$ systematic floor, with the
number of degrees of freedom and the probability to exceed. Second: statistical covariance alone,
truncated to its six leading principal components. Third: the first-row value split into the
calibration plane and the two predicted planes (diagonal blocks).}
\label{tab:chi2}
\small
\setlength{\tabcolsep}{4pt}
\begin{tabular}{lrrr}
\toprule
 & HM & GM & BHF \\
\midrule
$1.5\%$ floor & $3.1$ & $21.3$ & $127.7$ \\
degrees of freedom & $14$ & $18$ & $18$ \\
probability to exceed & $>0.99$ & $0.26$ & $10^{-18}$ \\
\midrule
no floor, 6 PCs & $4.2$ & $90$ & $451$ \\
\midrule
$z_s=0.5$ (6 points) & $0.4$ & $12.7$ & $111.6$ \\
$z_s=1.0$, $1.4$ (12 points) & $2.7$ & $12.2$ & $26.7$ \\
\bottomrule
\end{tabular}
\end{table}

Table~\ref{tab:chi2} summarises the results. With the adopted covariance the halo model gives
$\chi^2=3.1$ for 14 degrees of freedom, the Gil-Mar\'in bispectrum $21.3$ and \textsc{BiHalofit}
$127.7$, both for 18. The halo model is statistically consistent with the simulation at every source
redshift; that its $\chi^2$ lies well below the number of degrees of freedom indicates that the
$1.5\%$ floor is generous for it. The Gil-Mar\'in bispectrum is acceptable (probability to exceed
$0.26$), although its residuals are positive at nearly all radii and reach $4.5$--$5.4\%$ at $1.7'$ for
$z_s\le1$, where most of its $\chi^2$ accumulates. \textsc{BiHalofit} is excluded, chiefly by its
$11$--$15\%$ deficit below $4'$ at $z_s=0.5$ ($\chi^2=112$ for 6 points), but also at $z_s=1$
($\chi^2=20$ for 6 points).

The ranking is the same at the predicted source planes alone: at $z_s=1.0$ and $1.4$ the halo model gives $\chi^2=2.7$ for 12 points, against $12.2$ and $26.7$ for the two fits
(probabilities to exceed $>0.99$, $0.43$ and $0.009$). It is also unchanged for
other systematic floors: for $0.5$, $1$, $2$ and $3\%$ the halo model gives $\chi^2=18$, $5.7$, $2.0$ and $1.1$, the
Gil-Mar\'in fit $110$, $40$, $13$ and $7$, and \textsc{BiHalofit} $468$, $223$, $82$ and $42$. The same holds
when the floor is replaced by a principal-component truncation. With the statistical covariance alone, the inverse is
dominated by eigenmodes with eigenvalues $10^{-5}$--$10^{-4}$ times the leading one, which describe
small differences between strongly correlated points and are poorly determined from a single
realisation; all three models then give $\chi^2\gtrsim700$. Retaining the six leading principal
components yields $4.2$, $90$ and $451$, in the same order, while adding further components inflates
the $\chi^2$ of every model by large factors (Appendix~\ref{app:errors}).

Of the three models, only the halo model is within the errors at every redshift and radius,
including those at which it is a prediction. Two points should be noted here. First, the
halo model is calibrated on the same simulation, through four parameters, whereas the bispectrum fits
were calibrated on independent simulations; the fairer test is therefore at $z_s\ge1$, where the halo
model still attains a $\chi^2$ about five and ten times smaller than the two fits. Second, its advantage
is largest for low source redshifts and arcminute apertures, where the fits are least constrained; at
$z_s=1.4$ both fits approach the halo model ($\chi^2=3.4$ and $7.0$ against $1.8$ for 6 points).

\subsection{Dependence on cosmology}
\label{sec:cosmo}
\begin{figure}[H]
\centering
\includegraphics[width=0.65\textwidth]{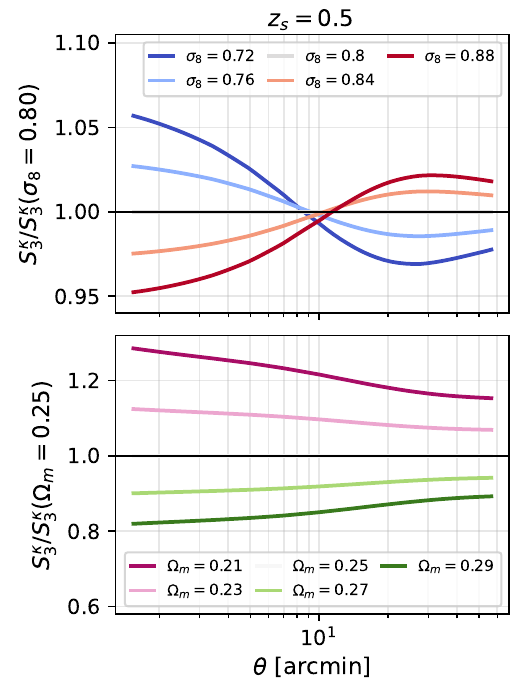}
\caption{Halo-model $\Sthree$ at $z_s=0.5$ relative to the MICE-GC cosmology, for $0.72\le\sigma_8\le0.88$
at $\Omega_m=0.25$ (top) and $0.21\le\Omega_m\le0.29$ at $\sigma_8=0.80$ (bottom). The transition
parameters are held fixed at their calibrated values.}
\label{fig:cosmoratio}
\end{figure}

\begin{figure}[H]
\begin{adjustwidth}{-\extralength}{0cm}
\centering
\includegraphics[width=\linewidth]{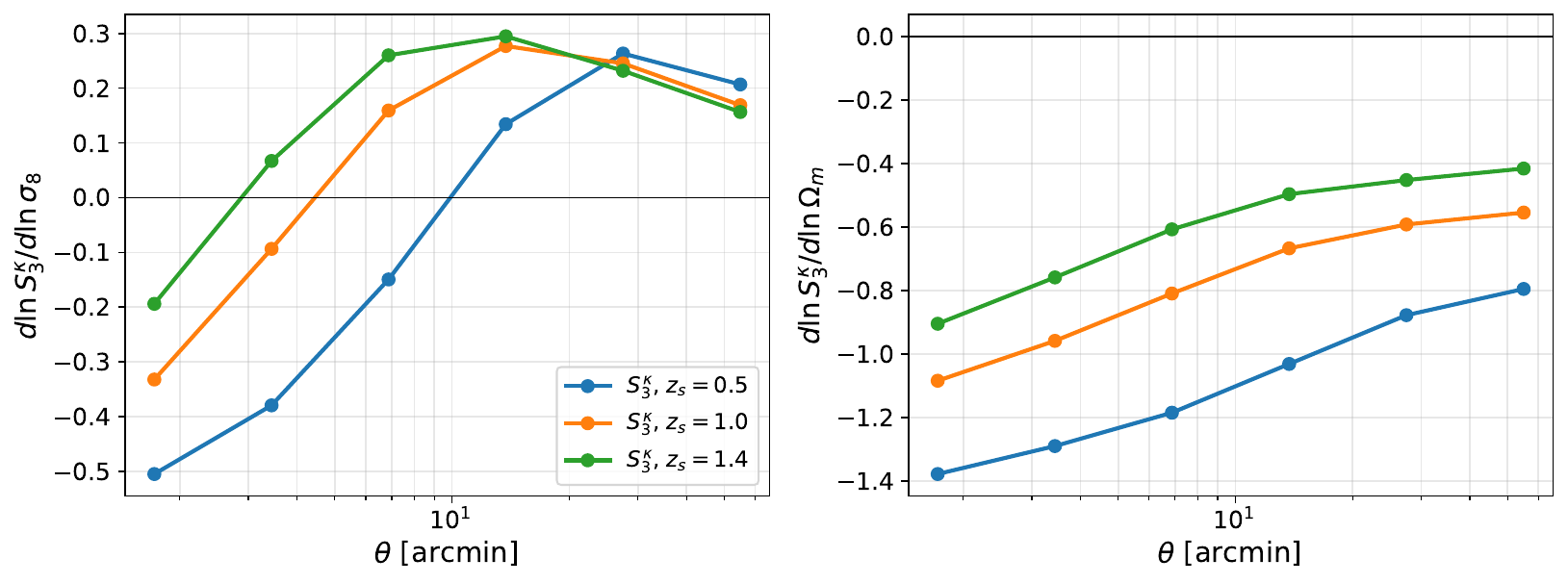}
\end{adjustwidth}
\caption{Logarithmic derivatives of the halo-model skewness with respect to $\sigma_8$ (left) and
$\Omega_m$ (right), at $z_s=0.5$, $1.0$ and $1.4$, around the MICE-GC cosmology. The transition
parameters are held fixed at their calibrated values.}
\label{fig:cosmo}
\end{figure}

The calibrated model can be used to predict how $\Sthree$ responds to the cosmological parameters. We
recompute it for $0.72\le\sigma_8\le0.88$ at $\Omega_m=0.25$ and for $0.21\le\Omega_m\le0.29$ at
$\sigma_8=0.80$, with $\Omega_b$, $h$ and $n_s$ fixed and the primordial amplitude rescaled to each
$\sigma_8$. These are wide variations around the reference MICE-GC cosmology, of $\pm10\%$ in $\sigma_8$
and $\pm16\%$ in $\Omega_m$, much larger than the current uncertainties on these parameters. The linear
spectrum, distances and lensing kernel, peak heights, mass function, bias,
mean matter density and multi-halo terms all follow the cosmology. The MICE-GC correction to the
mass function is applied as the ratio $R(M,z)$ of Eq.~(\ref{eq:hmfratio}) to the Despali form of each
cosmology, and the concentrations follow the cosmology-dependent \citet{Diemer2019} relation. The
transition parameters of Eq.~(\ref{eq:alphafit}), the truncation radius and the exclusion radius are
held fixed. Figure~\ref{fig:cosmoratio} shows $\Sthree$ relative to its value in the MICE-GC cosmology,
and Fig.~\ref{fig:cosmo} the logarithmic derivatives $\dd\ln X/\dd\ln p$, obtained from linear fits of
$\ln X$ against $\ln p$ over the grid.

The amplitude of fluctuations largely cancels in the ratio. Over the whole range of $\sigma_8$
considered, $\Sthree$ changes by at most $6\%$, whereas the variance and the third moment change by
factors of about $1.7$ and $2.7$; correspondingly, $\dd\ln\Sthree/\dd\ln\sigma_8$ lies between $-0.5$ and
$+0.3$ (Fig.~\ref{fig:cosmo}). The residual dependence changes sign with scale. In the one-halo
regime $\Sthree$ decreases with $\sigma_8$, because the one-halo skewness scales roughly as the inverse
abundance of the haloes that dominate the variance, $M\sim10^{14}\,\Msun h^{-1}$, which a larger
$\sigma_8$ makes more abundant. In the transition and multi-halo regimes it increases slightly, as
the transition moves to larger angles.

The dependence on the matter density is much stronger: varying $\Omega_m$ by $\pm16\%$ changes $\Sthree$
by up to $+28\%$ and $-18\%$ (Fig.~\ref{fig:cosmoratio}). Through the projected
Poisson equation the lensing efficiency is proportional to $\Omega_m$, $q\propto\Omega_m\chi(\chi_s-\chi)/\chi_s a$
(Eq.~\ref{eq:kappa}), so that $\kappa\propto\Omega_m\,\delta$ and $k_n\propto\Omega_m^n$ at fixed statistics of
the density field. The reduced skewness therefore scales as $\Sthree=k_3/k_2^2\propto\Omega_m^{-1}$. The
changes of the distances, the growth and the shape of the spectrum with $\Omega_m$ modify this
exponent: we find $\dd\ln\Sthree/\dd\ln\Omega_m\simeq-0.4$ to $-0.8$ on degree scales, close to the
$\Omega_m^{-0.8}$ scaling expected in the quasi-linear regime \citep{BernardeauVWM1997}, and a steeper
dependence, down to $-1.4$, on arcminute scales and for low-redshift sources.

These sensitivities are robust to the halo ingredients we can vary: holding the MICE-GC concentrations
fixed, or re-expressing the mass-function correction in terms of peak height and $\Omega_m(z)$, changes
the logarithmic derivatives by less than $0.1$. The main assumption is that the transition
parameters, calibrated in a single cosmology, do not themselves depend on cosmology. Below
$\sim30'$ this assumption dominates the uncertainty of the derived sensitivities, and it can be tested only with
simulations of different cosmologies.

\subsection{Relation to previous work}
On large, quasi-linear scales the tree-level calculation \citep{BernardeauVWM1997} fixes $\Sthree$
through the shape of the mode-coupling kernel; \citet{GaztanagaBernardeau1998} delimited its range of
validity, and \citet{FosalbaGaztanaga1998} showed that spherical collapse reproduces the tree-level
cumulants and captures loop corrections. Both the halo model and the bispectrum fits recover this
limit at our largest radii. To reach the arcminute regime, \citet{ScoccimarroFrieman1999} proposed
hyperextended perturbation theory, which \citet{Hui1999} projected to predict the convergence
skewness; effective-kernel fits \citep{ScoccimarroCouchman2001,GilMarin2012} and \textsc{BiHalofit}
\citep{Takahashi2020} later extended the bispectrum into the non-linear regime.
\citet{VanWaerbeke2001} projected the \citet{ScoccimarroCouchman2001} fit to the top-hat convergence
skewness and found it accurate to about $10\%$ against ray-tracing simulations, and the DES analyses
of convergence-map moments \citep{Gatti2020,Gatti2022}, which model the top-hat third moment in the
same way, report differences of up to $20\%$ between the \citet{ScoccimarroCouchman2001} and
\citet{GilMarin2012} fits at $\sim5'$ for the lowest-redshift sources. Consistently, we find that both
fits reproduce the MICE-GC skewness to $3$--$6\%$ at $z_s\ge1$ but not at $z_s=0.5$, where
\textsc{BiHalofit} is $11$--$15\%$ low below $4'$ and the Gil-Mar\'in fit $5\%$ high at $1.7'$ and
$55'$. Both fits were calibrated on three-dimensional bispectra over a limited range of wavenumbers,
and at low source redshift a given angular radius corresponds to smaller comoving scales, where the
fits are least constrained.

These residuals are consistent with the quoted accuracies of the fits once angular radii are
converted into wavenumbers. In the Limber approximation a lens plane at distance $\chi$ contributes to
multipole $\ell$ through $k=\ell/\chi$, and the top hat selects $\ell\lesssim1/\theta$, so that a radius
$\theta$ probes $k\approx1/(\chi_{\rm eff}\theta)$, where $\chi_{\rm eff}$ is the peak of the lensing
kernel ($740$, $1390$ and $1830\,\hMpc$ for $z_s=0.5$, $1.0$ and $1.4$). Integrating over the kernel with
the HMcode spectrum gives a median $k\simeq(0.8$--$1.3)/(\chi_{\rm eff}\theta)$ for the contributions
to the third moment, with a $16$--$84\%$ range from a quarter to $2.5$ times the median. The $1.7'$ radius
thus probes a median $k\simeq2\,h\,{\rm Mpc}^{-1}$ at $z_s=0.5$, with $16\%$ of the signal above
$k\simeq5\,h\,{\rm Mpc}^{-1}$, and $k\simeq1.4$ and $1.2\,h\,{\rm Mpc}^{-1}$ (up to $3.5$ and $3$) at
$z_s=1.0$ and $1.4$. \textsc{BiHalofit} is quoted to reproduce the matter bispectrum to $10\%$ for
$k<3\,h\,{\rm Mpc}^{-1}$ and $15\%$ for $k<10\,h\,{\rm Mpc}^{-1}$ in the Planck 2015 cosmology, and to about
$20\%$ for $k<3\,h\,{\rm Mpc}^{-1}$ in other cosmologies \citep{Takahashi2020}. Its $-15\%$ and $-11\%$
residuals at $1.7'$ and $3.4'$ for $z_s=0.5$ exceed the former bound but lie within the latter, which is
the relevant one for MICE-GC, and its residuals of at most $6\%$ at $z_s\ge1$ satisfy both. Since
$\Sthree$ averages the bispectrum over all triangle configurations and over broad ranges of wavenumber
and lens redshift, residuals as large as the quoted bound point to a coherent underprediction of the
one-halo regime rather than to random errors. The Gil-Mar\'in kernel was calibrated for
$0.03<k<0.4\,h\,{\rm Mpc}^{-1}$ and $z<1.5$, where it reproduces the bispectrum typically to better than
$5\%$ and never worse than $10\%$ \citep{GilMarin2012}. A median $k\lesssim0.4\,h\,{\rm Mpc}^{-1}$
corresponds to $\theta\gtrsim14'$ at $z_s=0.5$ and $\theta\gtrsim7'$ at $z_s\ge1$, where its $\Sthree$
residuals are at most $6\%$. At smaller radii the fit is extrapolated by up to a factor of about five in
median wavenumber, yet remains within $5.4\%$; its largest residuals, $+2.6$ to $+5.4\%$ at $1.7'$, occur
where the extrapolation is greatest. Part of this robustness stems from the ratio $\Sthree=k_3/k_2^2$,
in which coherent errors of the kernel and of the non-linear spectrum partly cancel; the HMcode
variance in the denominator, accurate to $2.5\%$ rms for $k<10\,h\,{\rm Mpc}^{-1}$ and $z<2$ \citep{Mead2021}, is common to
both fits. The projected skewness is therefore consistent with the quoted accuracies, which are nevertheless
insufficient for per-cent-level predictions of $\Sthree$ on arcminute scales for low-redshift
sources.

In a different approach, \citet{CoorayHu2001} computed the convergence bispectrum in the halo model and showed that the
small-scale skewness is dominated by rare, massive haloes, to the extent that it converges to its
mean value only in fields containing haloes above $10^{15}\,\Msun$. \citet{TakadaJain2002} found good
agreement between halo-model predictions for the variance, skewness and kurtosis of the lensing field
and ray-tracing simulations, with the small-scale kurtosis dominated by correlations within haloes
above $10^{14}\,\Msun$, and \citet{TakadaJain2003} validated a halo-model lensing three-point
function. \citet{Valageas2012a,Valageas2012b} combined perturbation theory with a halo model and
reproduced the ray-traced convergence power spectrum, bispectrum and real-space statistics better
than published fitting formulae. \citet{FosalbaPanSzapudi2005} compared halo-model two- and
three-point functions with $N$-body simulations and identified the halo profile, the halo boundary
and the one- to two-halo transition as the main sensitivities. Our results confirm that the
transition is the limiting ingredient for the skewness, and show that, as for the power spectrum
\citep{Mead2015,Mead2021}, it can be handled by smoothing the two regimes, provided the third moment
is smoothed more strongly than the variance and with an exponent that varies more slowly with scale.
A calibration at a single source redshift then predicts the skewness at the others to within $3\%$ at
all sub-degree radii, better than the bispectrum fits at every redshift. Because its ingredients are
explicit, the halo model also identifies where the fits fail: for low-redshift sources the arcminute
skewness is set by the one-halo term, which dominates at $1.7'$--$3.4'$, where \textsc{BiHalofit} is
$11$--$15\%$ low and the Gil-Mar\'in fit up to $5\%$ high.

\subsection{Summary}
Our main findings are the following.
\begin{enumerate}\setlength{\itemsep}{4pt}\setlength{\parskip}{0pt}
\item Mass-conserving truncated profiles, a mass function and
concentrations calibrated on the simulated haloes, a large-scale bias consistency term, halo
exclusion and tree-level multi-halo terms built on the linear spectrum yield a halo model free of
double counting of mass or clustering. Its variance is accurate in the deep one-halo and multi-halo
regimes but $11$--$34\%$ low in the transition.
\item The one- to two-halo transition controls the arcminute skewness. Between $1.7'$ and $14'$ the one-
and multi-halo terms are comparable, and their plain sum overpredicts $\Sthree$ by up to $39\%$ at the
smallest radius and underpredicts it by $3$--$9\%$ at $14'$--$28'$. Halo exclusion and the choice of
concentration--mass relation change $\Sthree$ by at most $10\%$ and $1.5\%$, both at the smallest
radius.
\item A four-parameter smoothing of the transition, calibrated at a single source redshift, suffices. Exponents for the variance and
the third moment that vary logarithmically with radius, the latter starting lower and growing more
slowly, calibrated at $z_s=0.5$ on the HMcode variance and the simulated skewness, reproduce $\Sthree$
to $2\%$ there and predict it to $3\%$ at $z_s=1.0$ and $1.4$ between $1.7'$ and $55'$. Neither a
constant exponent nor a third-moment exponent proportional to that of the variance achieves this.
\item The halo model outperforms the bispectrum fits. With the full covariance across radii and
source redshifts, including box repetition and a $1.5\%$ systematic floor, the halo model gives
$\chi^2=3.1$ for 14 degrees of freedom, against $21.3$ and $127.7$ for 18 for the Gil-Mar\'in and
\textsc{BiHalofit} bispectra. The ranking holds at the predicted redshifts alone, for floors between
$0.5$ and $3\%$, and under a principal-component truncation of the statistical covariance. The
Gil-Mar\'in fit is up to $5\%$ high at the smallest radius and \textsc{BiHalofit} $11$--$15\%$ low below
$4'$ at $z_s=0.5$; neither was calibrated on MICE-GC.
\item The skewness depends weakly on $\sigma_8$ and strongly on $\Omega_m$. With the transition held fixed,
the halo model gives $\dd\ln\Sthree/\dd\ln\sigma_8$ between $-0.5$ and $+0.3$, an order of magnitude below
the variance, negative in the one-halo regime and positive above $3'$--$10'$, depending on source redshift, and
$\dd\ln\Sthree/\dd\ln\Omega_m$ between $-1.4$ and $-0.4$, steepest for low-redshift sources and arcminute
apertures.
\end{enumerate}
Several caveats apply to the conclusions presented above: the transition is calibrated on the same simulation against which the model is
tested, albeit at a single source redshift; its redshift independence over $0.5\le z_s\le1.4$ is the
test it passes, and it remains to be verified for other cosmologies and simulations. The smoothing is
applied to the projected moments rather than to the three-dimensional spectra. The calibration
refers to the adopted truncation, $\eta_t=2$, and exclusion radius, $R_{\rm exc}=2\,\hMpc$, with which
the smoothing parameters are degenerate, and the cosmology dependence of Section~\ref{sec:cosmo}
assumes that the transition parameters themselves do not depend on cosmology. Finally, the errors derive from a single realisation of a
light cone that repeats its box, and at the smallest radii the residuals of all models exceed the
statistical errors, so that the $\chi^2$ values depend on the adopted systematic floor, although the
ranking of the models does not.

\paragraph*{The skewness as a cosmological probe.}
Because $\Sthree$ is largely insensitive to the amplitude of fluctuations, it responds to a different
combination of ingredients than the two-point function: the mode-coupling kernel on large scales,
and the halo boundary, exclusion and the one- to two-halo transition on arcminute scales. Its
cosmological dependence is correspondingly different (Section~\ref{sec:cosmo}): $\Sthree$ changes by at
most $6\%$ over a $\pm10\%$ range in $\sigma_8$, but scales roughly as $\Omega_m^{-1}$, as expected from the
projected Poisson equation, so that combined with the variance it can help break the
$\sigma_8$--$\Omega_m$ degeneracy of two-point statistics. The third
moment of convergence maps already contributes to cosmological constraints. In DES Year 3 data it
tightens the constraints on $S_8$ and $\Omega_m$ by about $15\%$ and $25\%$ relative to second moments
alone \citep{Gatti2022}, and, combined with other non-Gaussian statistics in a simulation-based
analysis, constrains $S_8$ to $2\%$ \citep{Gatti2024}. Joint analyses of second- and third-order shear
statistics in KiDS-1000 and DES Y3 have likewise improved on two-point constraints on $S_8$ and
$\Omega_m$ \citep{Burger2024,Gomes2025}. The KiDS-1000 analysis models the bispectrum with
\textsc{BiHalofit} \citep{Burger2024}; our results indicate that such fits lose accuracy on arcminute
scales for low-redshift sources, which matters most for the lowest tomographic bins. Stage-IV surveys
such as \emph{Euclid}, the Rubin Observatory LSST and the Roman Space Telescope will measure
higher-order lensing statistics with a precision that demands per-cent-level control of these
ingredients. The model presented here reaches $2$--$3\%$ at all source redshifts considered,
including the low-redshift, small-scale regime where current bispectrum fits are least accurate, and
each of its ingredients can be varied and marginalised over in a cosmological analysis.

% ===========================================================================

\vspace{6pt}

\funding{This research was funded by the Spanish Ministerio de Ciencia, Innovaci\'on y Universidades, MCIU/AEI/10.13039/501100011033/, projects PID2022-138896NB and PID2025-168567OB-C62; the European Research Executive Agency HORIZON-MSCA-2021-SE-01 Research and Innovation programme under the Marie Sk\l{}odowska-Curie grant agreement number 101086388 (LACEGAL); and the programme Unidad de Excelencia Mar\'ia de Maeztu, project CEX2020-001058-M.}

\dataavailability{The MICE-GC simulation data used in this work are publicly available through CosmoHub (\url{https://cosmohub.pic.es}). The halo-model code and derived data products are available from the author upon reasonable request.}

\acknowledgments{This paper is dedicated to Emili Elizalde, thanks to whom I could develop a research career. The author thanks Marco Gatti, Enrique Gazta\~naga, and Elizabeth Gonzalez for useful comments on the manuscript. This work has made use of CosmoHub \citep{Carretero2017,Tallada2020}, developed by PIC (maintained by IFAE and CIEMAT) in collaboration with ICE-CSIC. During the preparation of this study, the author used Claude (Anthropic, Opus 5.5) for developing efficient code for some of the halo-model computations and for checking the grammar. The author has reviewed and edited the output and takes full responsibility for the content of this publication.}

\conflictsofinterest{The author declares no conflicts of interest.}

\abbreviations{Abbreviations}{
The following abbreviations are used in this manuscript:
\\

\noindent
\begin{tabular}{@{}ll}
BHF & \textsc{BiHalofit} non-linear bispectrum fit\\
DES & Dark Energy Survey\\
GM & Gil-Mar\'in et al. effective-kernel bispectrum fit\\
HM & Halo model\\
KiDS & Kilo-Degree Survey\\
MICE-GC & MICE Grand Challenge simulation\\
NFW & Navarro--Frenk--White profile
\end{tabular}
}

\appendixtitles{yes}
\appendixstart
\appendix
\section{Statistical errors and covariance}
\label{app:errors}

\subsection{Jackknife covariance}
We divide the sky into $N=192$ equal-area \textsc{healpix} regions ($N_{\rm side}=4$) and store for
each region, radius and source plane the sums $\sum\kbar^n$,
$n=0\ldots3$, of the top-hat-smoothed map. Removing region $k$ from the sums gives the delete-one
estimates $x_i^{(k)}$ of every element $i$ of the data vector (the moments at all radii and source
planes) at once, with the mean recomputed from the remaining sky, and
\begin{equation}
C^{\rm JK}_{ij}=\frac{N-1}{N}\sum_{k=1}^{N}\big(x_i^{(k)}-\bar x_i\big)\big(x_j^{(k)}-\bar x_j\big).
\label{eq:cjk}
\end{equation}
Because the same region is removed at every radius and source plane, Eq.~(\ref{eq:cjk}) also gives
the covariance between radii and between source planes. The full-sky $\Sthree$ recomputed from the
region sums agrees with the measurement of Section~\ref{sec:tophat} to better than $0.5\%$. For the
$p=18$ values of $\Sthree$ the inverse covariance is multiplied by the Hartlap factor $(N-p-2)/(N-1)$,
$0.90$. Using $48$ regions ($N_{\rm side}=2$) instead changes the errors on $\Sthree$ by at most
$12\%$ and gives $\chi^2=2.2$, $14.4$ and $88.0$ for the three models of Section~\ref{sec:best}, with
the same ranking, but a poorly determined 18-point covariance (Hartlap factor $0.60$).

\subsection{Repetition of the simulation box}
The MICE-GC light cone is built by replicating the $L=3072\,\hMpc$ box around an observer at one of
its corners. No point is seen twice for $z_s=0.5$ ($\chi_s=1346\,\hMpc<L/2$), but at $z_s=1.0$ and
$1.4$ a box point has on average $1.96$ and $4.04$ copies inside the cone, all at $\chi>L/2$. The
jackknife treats these copies as independent and therefore underestimates the error. Because the
repeated volume lies far from the observer, where the lensing weight is small, we weight each copy by
the halo-model contribution to the moment per unit comoving distance, $\dd k_n/\dd\chi$, and take the
copies as fully correlated, which gives an upper bound on the inflation. The resulting factors for
$k_3$ are $\sqrt{R}=1.03$--$1.05$ at $z_s=1.0$ and $1.22$--$1.32$ at $z_s=1.4$ for
$1.7'\le\theta\le27'$. Weighting per unit volume instead, as appropriate for noise from individual
haloes, gives at most $1.02$. We scale the covariance of $\Sthree$ as $C_{ij}\to\sqrt{R_iR_j}\,C_{ij}$,
interpolating in $\ln\theta$ and holding the factor constant beyond $27'$.

\subsection{Systematic floor and conditioning}
\begin{figure}[H]
\centering
\includegraphics[width=0.85\textwidth]{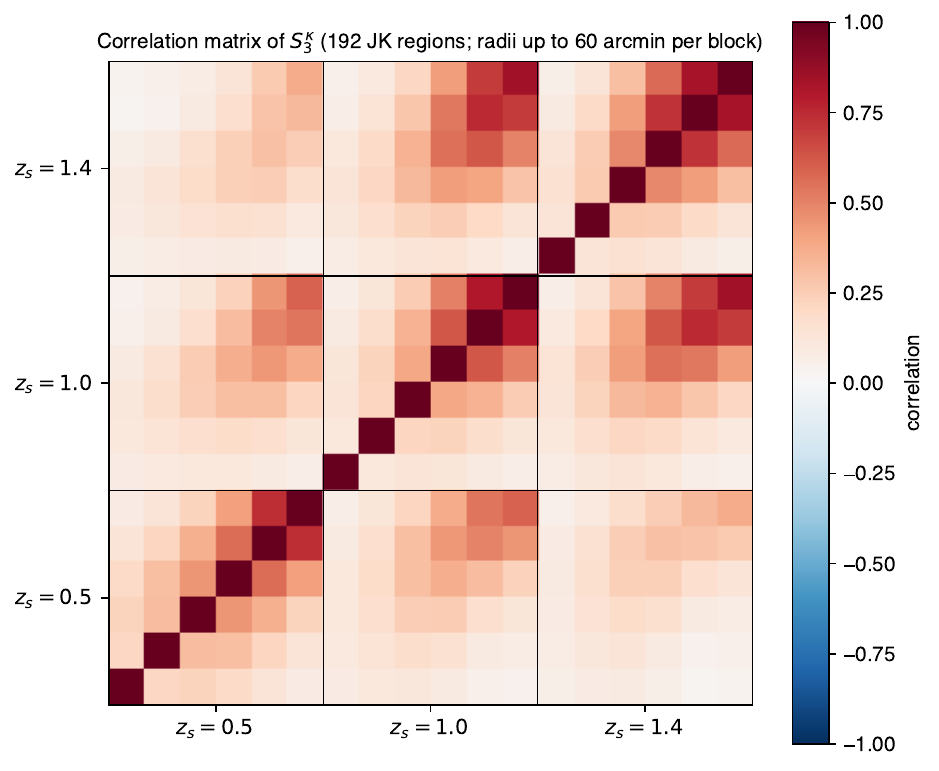}
\caption{Correlation matrix of the adopted covariance of $\Sthree$ (192 jackknife regions, scaled
by the box-repetition factors and with the $1.5\%$ systematic floor) for the six radii
$1.7'\le\theta\le55'$ (increasing within each block) of the three source planes.}
\label{fig:corr}
\end{figure}

Neighbouring radii are correlated at the $0.9$ level and the source planes at $0.6$--$0.9$, so
the correlation matrix of the 18 values of $\Sthree$ has a condition number of $7.7\times10^4$, with
eigenvalues from $10.2$ down to $10^{-4}$ (192 regions). The smallest eigenmodes, small differences
between strongly correlated points, are poorly measured by a single realisation and dominate a
direct inversion. We add to the diagonal a systematic floor $(f\,S^{\rm sim}_{3,i})^2$ with
$f=1.5\%$, which accounts for systematic errors of the measurement and of the comparison (map
resolution, the Born approximation, the light-cone construction) at the level of the smallest
statistical errors, and at the same time regularises the covariance. With the floor the condition number is $80$
and the smallest eigenvalue $0.07$ (Fig.~\ref{fig:corr}). The $\chi^2$ for floors from $0.5$ to $3\%$
is given in Section~\ref{sec:best}.

\subsection{Principal-component truncation}
As a check independent of the floor, we write the statistical covariance as $\mathsf C=\mathsf
D\,\mathsf R\,\mathsf D$, with $\mathsf D$ the diagonal of errors and $\mathsf R=\sum_i\lambda_i\vec
v_i\vec v_i^T$ the correlation matrix, and keep its $m$ leading components,
\begin{equation}
\chi^2_m=\frac{N-p-2}{N-1}\sum_{i=1}^{m}\frac{\big(\vec v_i\cdot\mathsf D^{-1}\vec r\big)^2}{\lambda_i},
\label{eq:chi2pc}
\end{equation}
with $\vec r$ the residual vector. Without the floor the eigenvalues are $10.2$, $3.4$, $2.1$,
$0.96$, $0.65$, $0.27$, $0.19$, $0.09$, and from $0.08$ down to $10^{-4}$ for the remaining ten. For $m=3$, $4$, $6$
and $8$ the halo model gives $\chi^2_m=0.3$, $0.3$, $4.2$ and $18$, the Gil-Mar\'in fit $21$,
$26$, $90$ and $282$, and \textsc{BiHalofit} $102$, $294$, $451$ and $1037$; with all 18
components the values are $714$, $2250$ and $3038$. The rapid growth beyond $m=6$ marks the poorly
measured modes. With the floor, which lifts the smallest eigenvalue to $0.07$, $\chi^2_m$ grows smoothly with
$m$ to the values of Table~\ref{tab:chi2}, without such a jump. The leading component is a coherent change of $\Sthree$ at all radii and
source planes, weighted towards large radii; the next ones are tilts between small and large radii
and between the source planes.

\subsection{Calibration of the transition}
The calibration of Eq.~(\ref{eq:alphafit}) uses the vector $[\ln k_2(\theta_i),\ln\Sthree(\theta_i)]$
at the six radii of $z_s=0.5$, with the jackknife covariance of the simulated $\ln k_2$ and
$\ln\Sthree$ (192 regions, 12 points, Hartlap factor $0.93$) and the $1.5\%$ floor on the diagonal.
The model variance is compared with the projected HMcode variance, which is assigned the
simulation's errors. Replacing HMcode by the MICE-GC variance, or fitting the three source planes
jointly with the covariance between them, changes the four numbers by up to $0.02$ and the model
$\Sthree$ by less than $1.5\%$ at all radii and source planes.

% ===========================================================================
\section{Non-linear bispectrum fits}
\label{app:nlb}

Both fits are evaluated with the linear spectrum $P_{\rm lin}(k,z)$ of Section~\ref{sec:plin} and
projected with Eq.~(\ref{eq:kappa3}). The integral over $\vec\ell_1$, $\vec\ell_2$ is computed in the
variables $x_i=\ell_i\theta$, on $24$ logarithmically spaced values between $0.03$ and $50$ for each of
$x_1$, $x_2$ and an $8$-point Gauss--Legendre quadrature for the angle between them, with
$k_i=\ell_i/\chi$ at each lens distance. The skewness is $\ex{\kbar^3}/\sigma^4$, with $\sigma^2$ the
top-hat variance of the projected HMcode spectrum \citep{Mead2021}.

\subsection{Gil-Mar\'in effective kernel}
The bispectrum is Eq.~(\ref{eq:bnl}), with $P_{\rm NL}$ from HMcode and the kernel of
Eq.~(\ref{eq:f2eff}), whose coefficients for a wavenumber $k$ at redshift $z$ are
\citep{ScoccimarroCouchman2001,GilMarin2012}
\begin{align}
a(n,k)&=\frac{1+\sigma_8^{a_6}(z)\,[0.7\,Q_3(n)]^{1/2}\,(qa_1)^{n+a_2}}{1+(qa_1)^{n+a_2}},\\
b(n,k)&=\frac{1+0.2\,a_3\,(n+3)\,(qa_7)^{n+3+a_8}}{1+(qa_7)^{n+3.5+a_8}},\\
c(n,k)&=\frac{1+4.5\,a_4\,[1.5+(n+3)^4]^{-1}\,(qa_5)^{n+3+a_9}}{1+(qa_5)^{n+3.5+a_9}},
\end{align}
with $q=k/k_{\rm NL}(z)$, $k_{\rm NL}^3P_{\rm lin}(k_{\rm NL},z)/2\pi^2=1$, $n=\dd\ln P_{\rm lin}/\dd\ln k$
the local slope of the linear spectrum, $\sigma_8(z)$ the linear amplitude at redshift $z$, and
$Q_3(n)=(4-2^n)/(1+2^{n+1})$. The nine parameters are $a_1=0.484$, $a_2=3.740$, $a_3=-0.849$,
$a_4=0.392$, $a_5=1.013$, $a_6=-0.575$, $a_7=0.128$, $a_8=-0.722$ and $a_9=-0.926$
\citep{GilMarin2012}. On large scales $a=b=c=1$ and the kernel reduces to the tree-level $F_2$. The
fit was calibrated for $0.03<k<0.4\,h\,{\rm Mpc}^{-1}$ and $z<1.5$.

\subsection{\textsc{BiHalofit}}
\textsc{BiHalofit} \citep{Takahashi2020} writes the bispectrum as the sum of a one-halo-like and a
three-halo-like term,
\begin{equation}
B=B_{\rm 1h}+B_{\rm 3h},
\end{equation}
in terms of $q_i=k_ir_\sigma(z)$, where $r_\sigma$ is the radius at which the Gaussian-filtered linear
variance is unity. The one-halo-like term is a product over the three sides,
\begin{equation}
B_{\rm 1h}=\prod_{i=1}^{3}\frac{1}{a_nq_i^{\alpha_n}+b_nq_i^{\beta_n}}\,\frac{1}{1+(c_nq_i)^{-1}},
\end{equation}
and the three-halo-like term is a tree-level bispectrum with a modified kernel and spectrum, damped
on small scales,
\begin{equation}
\begin{aligned}
B_{\rm 3h}={}&2\Big[\big(F_2(\vec k_1,\vec k_2)+d_nq_3\big)P_E(k_1)P_E(k_2)+\text{2 cyc.}\Big]\\
&\times\prod_{i=1}^{3}\frac{1}{1+e_nq_i},
\end{aligned}
\end{equation}
\begin{equation}
\begin{aligned}
P_E(k)={}&\frac{1+f_nq^2}{1+g_nq+h_nq^2}\,P_{\rm lin}(k)\\
&+\frac{1}{m_nq^{\mu_n}+n_nq^{\nu_n}}\,\frac{1}{1+(p_nq)^{-3}} .
\end{aligned}
\end{equation}
The coefficients $a_n,\dots,p_n$, $\alpha_n,\beta_n,\mu_n,\nu_n$ are powers of ten of low-order
polynomials in the effective slope of the linear spectrum at $r_\sigma$ and in $\log_{10}\sigma_8(z)$;
$a_n$, $\alpha_n$ and $\beta_n$ also depend on the triangle shape through
$r_1=k_{\rm min}/k_{\rm max}$ and $r_2=(k_{\rm mid}+k_{\rm min}-k_{\rm max})/k_{\rm max}$, and $d_n$ on
$\Omega_m(z)$. Their values are given by \citet{Takahashi2020}; we use them as in the reference code.
The fit was calibrated on simulations of the Planck 2015 cosmology and 40 $w$CDM variants, for
$k\lesssim10\,h\,{\rm Mpc}^{-1}$ and $z\le3$.

% ===========================================================================

\begin{adjustwidth}{-\extralength}{0cm}

\reftitle{References}

\PublishersNote{}
\end{adjustwidth}
\end{document}